\documentclass[
amsmath,amssymb,
aps,prapplied,reprint,10pt,floatfix,
]{revtex4-2}

\usepackage{graphicx}
\usepackage{subfigure}
\usepackage{amsmath}
\usepackage{amssymb}
\usepackage{bm}
\usepackage{color}
\usepackage[colorlinks=true,citecolor=blue,urlcolor=blue,linkcolor=blue,hyperfigures=true]{hyperref}
\usepackage{multirow}
\usepackage{braket}
\usepackage{bigdelim}
\usepackage{blkarray} 

\usepackage[dvipsnames]{xcolor}

\usepackage[colorinlistoftodos]{todonotes}
\usepackage{changes}
\definechangesauthor[color=red]{PB}

\begin{document}


\title{Ultracold atom accelerometer in the Raman double diffraction regime in microgravity}

\author{Romain Calviac}
\author{Matteo Marchesini}
\author{Iratxe Beitia Fernandez}
\author{Ali Mouttaki}
	\altaffiliation[Also at: ]{Institut für Quantenoptik, Gottfried Whilhelm Leibniz, Universität Hannover, Germany}
\author{Julien Le Mener}
\author{Clément Metayer}
\author{Baptiste Battelier}
\affiliation{LP2N, Laboratoire Photonique, Num\'{e}rique et Nanosciences, Universit\'{e} Bordeaux--IOGS--CNRS:UMR 5298, 1 rue Fran\c{c}ois Mitterrand, 33400 Talence, France}



\date{\today}


\begin{abstract}
Ultracold atom accelerometers are considered as promising sensors for the next generation of space missions from Earth observation to fundamental physics. Here, we performed an atom accelerometer in microgravity using a Bose Einstein condensate of Rubidium atoms. We led a statistical study of the atom interferometer in the double diffraction regime by repeating a thousand times the experimental sequence, and demonstrated an acceleration sensitivity of $3.9 \pm 0.2 \times 10^{-7}$\,m/s$^{2}$ per shot, for a total interrogation time $2T= 200$\,ms. We developed a model to evaluate the contrast loss due to parasitic transitions and the instability of the ultracold atom source, which is validated by the experimental data.

\end{abstract}

\maketitle
\section{Introduction}
\label{sec:Introduction}

Since their first demonstration in the early 1990s, atom interferometers have proven to be exquisite absolute inertial sensors. 
High precision measurements of acceleration  using cold atoms raises strong interests for many applications, including inertial navigation~\cite{JEKELI2005}, gravimetry and gradiometry~\cite{Menoret2018,Freier2016,Zhang2023,Janvier2022,Snadden1998,Lyu2022} and fundamental physics~\cite{Aguilera2014,el-neajAEDGEAtomicExperiment2020}. On Earth, cold atoms sensors are ultimately limited by the free fall of the atomic cloud. This limitation can be overcome in space where cold atom accelerometers are considered as the next technology breakthrough for future space missions of accelerometry~\cite{levequeCARIOQADefinitionQuantum2023}, Earth observation~\cite{levequeGravityFieldMapping2021} and fundamental physics such as the test of the universality of free fall~\cite{struckmann_platform_2024}.
 
Performing atom interferometry in microgravity on dedicated platforms such as drop towers~\cite{Muentinga2013,Raudonis2023}, space stations~\cite{Williams2024} or zero-g aircrafts~\cite{Geiger2011, Barrett2016} allows to extend the interrogation time, and thus the sensitivity of these quantum sensors, paving the way towards future space missions. These large scale atom interferometers require Bose Einstein Condensates (BEC) to limit the atomic cloud expansion, and the production of BECs in microgravity has been demonstrated on sounding rockets~\cite{Lachmann2021} and onboard space stations~\cite{Gaaloul2022,xiong_quantum_2026}.

Unfortunately the aforementioned microgravity platforms have usually limited access, slowing down the data rate required to characterize the performances of a cold atom accelerometer. Nevertheless, our team previously demonstrated an extensive study of atom interferometry in microgravity in a lab-based 3 meter high Einstein Elevator, allowing highly repetitive and reproducible measurements~\cite{pelluetAtomInterferometryEinstein2025}. These experiments were performed using thermal atoms, leading to contrast loss due to residual rotations of the platform and to a diffraction process which differs from the double diffraction regime of the space-based ultracold atom inertial sensors.

Here we demonstrate an ultracold atom accelerometer operating in microgravity, which faithfully reproduces the conditions of a space-based atom accelerometer. In this paper, we first present an atom interferometer
operating in the Raman double-diffraction regime using a $^{87}\mathrm{Rb}$ Bose Einstein condensate on the Einstein Elevator in Bordeaux (EEB). 
We then evaluate the performances of the atom accelerometer in microgravity by correlating with a classical accelerometer at short interrogation time $T$, and by using a Bayesian analysis at long interrogation time. 
The optimized acceleration sensitivity of
$3.9 \pm 0.2\times10^{-7}\,\mathrm{m/s^{2}}$ per shot is obtained for $2T = 200\,\mathrm{ms}$. 
Finally, we develop a numerical model to explain the limited contrast observed experimentally due to parasitic transitions and the instability of the ultracold atom source. The good matching with the experimental data validates our model and provides tracks for a future optimization of the current
experimental set up.

\section{Atom interferometry in the Double diffraction regime}
\label{sec:DoubleDiffraction}

\begin{figure*}[!tb]
	\centering
	\includegraphics[width=0.99\textwidth]{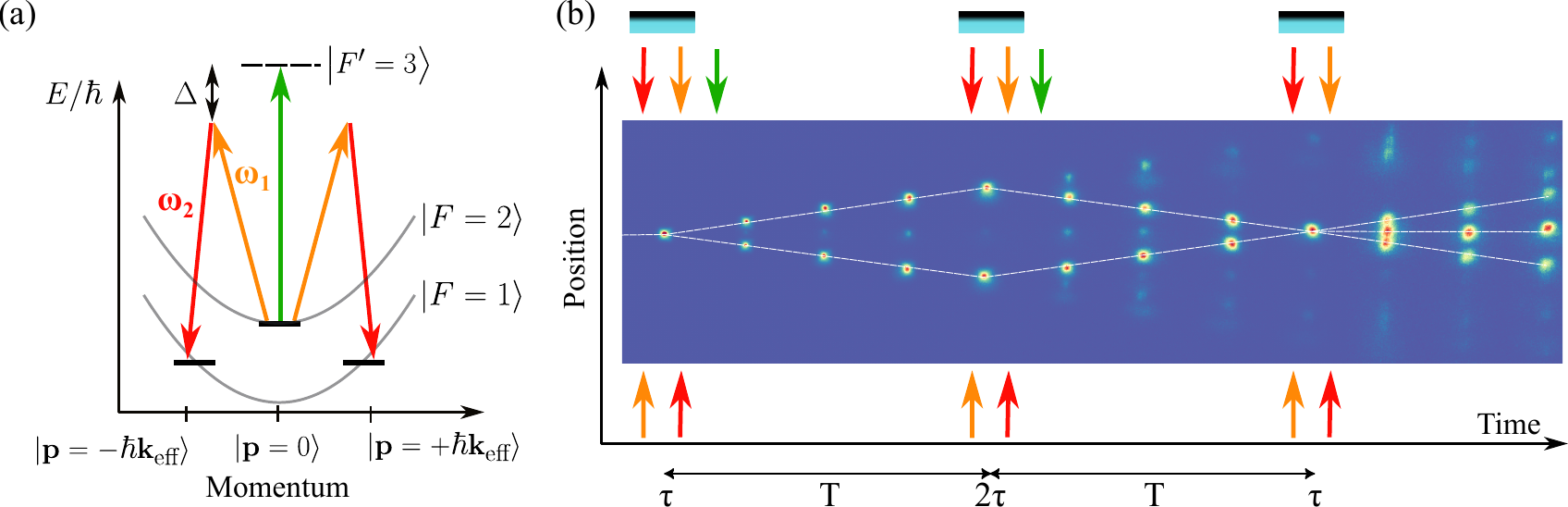}
	\caption{
		\textbf{Raman double diffraction with ultracold atoms in microgravity.}
		(a) Three-level system of the double-diffraction Raman transition.
		The orange and red arrows represent the Raman laser
		frequencies $\omega_1$ and $\omega_2$, respectively. $\Delta$ is the one-photon detuning from the intermediate state $\ket{F'=3}$. 
		The other hyperfine states $\ket{F'}$ are not represented.
		The green
		arrow denotes the resonant blast laser used to remove the atoms in the internal state $\ket{F=2}$.
		(b) Sequential spatial fluorescence images of the ultracold wave packets during and after the
		double-diffraction atom interferometer for an interrogation time $2T=160\,\mathrm{ms}$.} 
		
	\label{fig:DD Ultracold Microgravity}
\end{figure*}
Our atom interferometer relies on two-photon Raman transitions performed with a two-frequency single laser beam retro-reflected by a reference mirror to define the phase reference. This configuration leads to two possible counter-propagating Raman transitions. 
In ground-based experiments, the Doppler shift induced by the free fall of the atoms lifts the degeneracy between the two opposite momentum-transfer processes. This allows to perform a single Raman transition by tuning the difference of the two frequencies, leading to an effective two-level system.

On the contrary, in a microgravity environment the relative velocity between the center of mass of the atoms and the reference mirror is null, and the two counter-propagating Raman transitions are simultaneously resonant.
Consequently, atom interferometry with BECs in microgravity leads to the double-diffraction (DD) regime. 
However, this configuration introduces additional couplings to unwanted higher-order momentum states, as well as to undesired internal states. The resulting complex multilevel system therefore requires further investigation, both experimentally and theoretically~\cite{hePhaseShiftDoublediffraction2021,Kanthak2026}.

For this study, we produce a $^{87}$Rb ultracold atom source containing approximately $6\times10^4$ atoms, partially condensed with a BEC fraction of $45\pm10\,\%$ of expansion energy $k_{\mathrm{B}}\times(2\pm1)\,\mathrm{nK}$. 
The thermal component corresponds to a temperature of $20\pm10\,\mathrm{nK}$. The fluctuations are due to the mechanical instability of the dipole trap during the movement of the platform. 
The atoms are then prepared in the magnetically insensitive initial state $\left|F=2,m_F=0\right\rangle$ using spin distillation, followed by a succession of microwave pulses. 
Further details on the atomic source preparation are provided in Appendix\,\ref{app:PrepSource}.

The double-diffraction process relies on two counter-propagating Raman transitions that simultaneously couple the initial state $\left|F=2,\mathbf{p}=0\right\rangle$ to the two momentum states
$\left|F=1,\mathbf{p}=+\hbar\mathbf{k}_{\mathrm{eff}}\right\rangle$
and
$\left|F=1,\mathbf{p}=-\hbar \mathbf{k}_{\mathrm{eff}}\right\rangle$, where $\mathbf{k}_{\mathrm{eff}}$ is the effective wave vector.
  These transitions are driven by two laser frequencies, $\omega_1$ and $\omega_2$, detuned from the excited hyperfine level $\ket{F'=3}$ of the $D_2$ line with  a one-photon detuning $\Delta$ ranging from $-1.2$ to $-1.98\,\mathrm{GHz}$, in order to mitigate the spontaneous emission [Fig.\,\ref{fig:DD Ultracold Microgravity}(a)].
The two-photon resonance condition is fulfilled when
\begin{equation}
	\omega_1-\omega_2 = \omega_{\mathrm{HF}}-\omega_{\mathrm{R}},
\end{equation}
where $\omega_{\mathrm{HF}}=6.834\,\mathrm{GHz}$ is the hyperfine splitting frequency and $\omega_{\mathrm{R}} \simeq 2\pi\times15\,\mathrm{kHz}$ is the two-photon recoil frequency. The two Raman frequencies are sent through a collimator with a $e^{-2}$ radius of $9.2$\,mm, before being retroreflected in a crossed linear polarization configuration lin$\perp$lin by a mirror, located outside the vacuum chamber. 

Fig.\,\ref{fig:DD Ultracold Microgravity}(b) shows a series of spatial
fluorescence images acquired during and after the double-diffraction
atom interferometer for an interrogation time of
$2T = 160\,\mathrm{ms}$. The expansion energy of the cloud is much
smaller than the two-photon recoil energy, allowing the different
momentum states to be spatially resolved.
The interferometric
sequence corresponds to a Mach--Zehnder configuration, consisting of three
successive light pulses separated by two free-evolution
periods of duration $T$. 
The first beamsplitter pulse of duration $\tau$ splits the atomic wave
packet into a coherent superposition of two momentum states,
$\left|F=1,\mathbf{p}=+\hbar \mathbf{k}_{\mathrm{eff}}\right\rangle$ and
$\left|F=1,\mathbf{p}=-\hbar\mathbf{k}_{\mathrm{eff}}\right\rangle$.
The mirror pulse of duration $2\tau$ reverses the momentum of the two wave packets without changing the internal state, which are finally recombined by the last beamsplitter pulse.


A blast laser pulse is applied $3$\,ms after the first beamsplitter and mirror pulses respectively to remove the
unwanted diffraction order remaining in the initial $\ket{F=2}$
state [Fig.\,\ref{fig:DD Ultracold Microgravity}(b)]. This $400\,\mathrm{\mu s}$-long pulse is produced by a
non-retroreflected laser beam with an intensity of
$140\,\mathrm{\mu W/cm^2}$, resonant with the transition from the
$\ket{F=2}$ ground state to $\ket{F'=3}$. 
At the output of the
interferometer, the two wavepackets interfere, resulting in three output ports: $\ket{F=2,\mathbf{p}=0}$ and
$\ket{F=1,\mathbf{p}=\pm\hbar \mathbf{k}_{\mathrm{eff}}}$.

In the presence of a constant acceleration $\mathbf{a}$, the population ratio $r$ between $\ket{F=1,\mathbf{p}=\pm\hbar \mathbf{k}_{\mathrm{eff}}}$ and $\ket{F=2,\mathbf{p}=0}$ 
oscillates as a function of the
interferometric phase $\phi$:
\begin{equation}
	r = A\cos(\phi) + B
\end{equation}
where $B$ is the offset and $2A$ the contrast of the atomic fringes. The phase shift in double diffraction is multiplied by 2 compared to single diffraction:

\begin{equation}
	\phi = 2 \mathbf{k}_{\mathrm{eff}} \cdot \mathbf{a} ~ T^2.
\end{equation}

The population ratio $r$ is measured with two detection
methods. Spatially resolved fluorescence imaging on a EMCCD camera provides access to the external
momentum states, $r$ being determined by the ratio of
the atom number in the two states $\ket{\mathbf{p}=\pm\hbar \mathbf{k}_{\mathrm{eff}}}$ compared to the total atom number in all three output ports.
Alternatively, the spectroscopy detection system using a photomultiplier (PMT) collects the fluorescence signal emitted by the atoms during a state-dependent light pulse, and provides access
to the internal states. $r$ is then estimated by the ratio of the atom number in $\ket{F=1}$ and the total atom number.

\begin{figure*}[!tb]
	\centering
	\includegraphics[width=\textwidth]{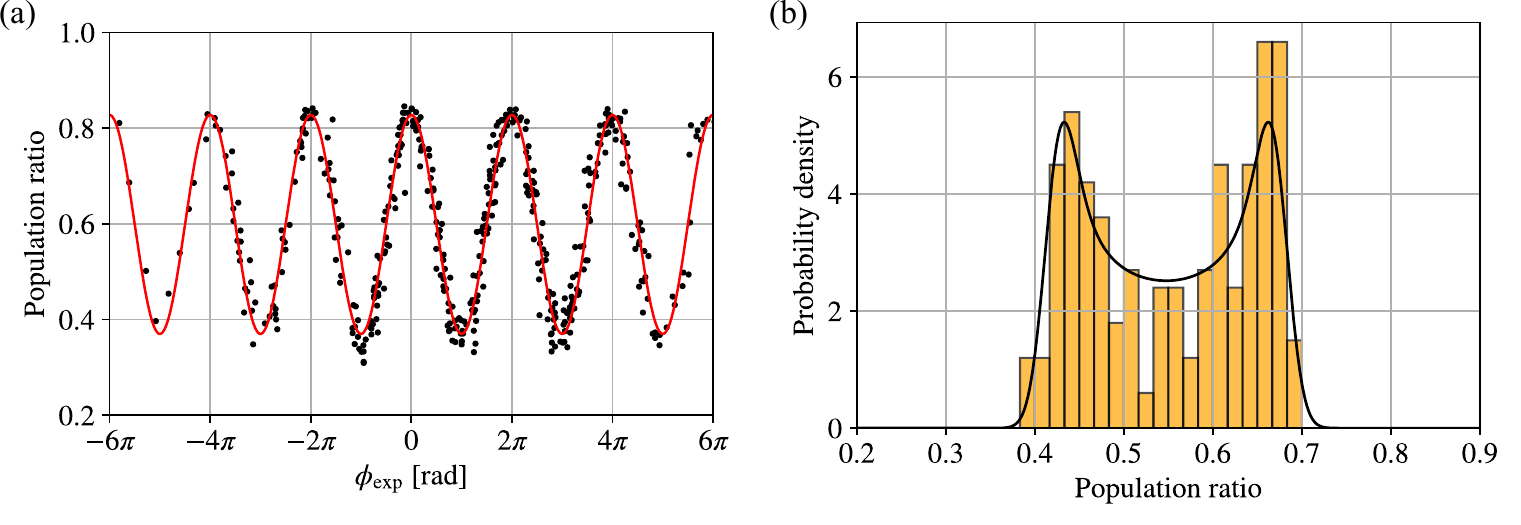}
	\caption{\textbf{Atom interferometry in the double-diffraction regime.}
		(a) Interference fringes reconstructed by correlating the population ratio $r$ (measured with spectroscopy detection) and the measurement of the mechanical accelerometer $\phi_{\rm exp}$ for an interrogation
		time $2T = 13\,\mathrm{ms}$.
		The mean acceleration phase due to the bias of the mechanical accelerometer has been removed.
		The red curve represents the sinusoidal fit confirming the scale factor of the atom interferometer in the double diffraction regime.
		(b) Probability distribution of the population ratio over 200 shots 
		for an interrogation time $2T = 200\,\mathrm{ms}$. The black curve represents the
probability distribution provided by the Bayesian analysis.}
	\label{fig:DD_atom_interferometry}
\end{figure*}

In double diffraction, a direct scan of the atomic fringe is not possible with the Raman laser phase, as opposed to single diffraction~\cite{levequeEnhancingAreaRaman2009}. However, the vibrations of the platform scan naturally the acceleration phase $\phi$ over more than one interferometer fringe even at
short interrogation times, and the atomic signal can then be
reconstructed by correlating it with the acceleration measured by
a mechanical accelerometer attached to the reference mirror~\cite{Lautier2014}. The expected phase shift $\phi_{\rm exp}$ is calculated by convolving the measured time-dependent acceleration $\mathbf{a}(t)$ with the
interferometer acceleration sensitivity function $g_a(t)$\,\cite{Cheinet2008}, including a factor of two in the double diffraction case:

\begin{equation}
	\phi_{\rm exp} =
	\int_0^{2T+4\tau}
	g_a(t)~\mathbf{a}(t)\cdot 2\mathbf{k}_{\mathrm{eff}}~dt.
	\label{eq:acc_phase}
\end{equation}

By repeating the experiment
over $470$ shots, Fig.~\ref{fig:DD_atom_interferometry}(a) shows the reconstructed atomic fringes $r(\phi_{\rm exp})$
for an interrogation time of $2T = 13\,\mathrm{ms}$ and $\Delta=-1.98$\,GHz. These results
demonstrate that our atom interferometer successfully operates in
the double-diffraction regime, and confirm its sensitivity to
acceleration with an increase of the scale factor by a factor of two
compared to single diffraction.



\section{Performance of the cold atom accelerometer in microgravity}
\label{sec:PerformanceCAA}

Before evaluating the performances, the bias drift of the mechanical accelerometer is corrected by applying a sliding sinusoidal fit over a $30$-point window to the full time series and remove the temporal drift of the extracted phase shift. Then 
the corrected fringes are fitted by a sinusoidal function to extract the interferometer contrast of $2A=46$\,\% [Fig.
~\ref{fig:DD_atom_interferometry}(a)]. This enables us to estimate the acceleration sensitivity $\sigma_a$ of the hybrid atom sensor at mid-fringe. The single-shot acceleration sensitivity is determined from the standard deviation of the fit residuals, $\sigma_{\mathrm{residual}}$, and the slope of the interferometer fringe at mid-fringe $2 A k_{\mathrm{eff}} T^2$:

\begin{equation}
	\sigma_a
	=
	\frac{\sigma_{\mathrm{residual}}}
	{2 A k_{\mathrm{eff}} T^2},
	\label{eq:sensitivity}
\end{equation}

For a short interrogation time $2T=13\,\mathrm{ms}$, we achieve an acceleration sensitivity of $1.5\times10^{-4}\,\mathrm{m/s^{2}}$ per shot.

Due to the acquisition noise and the self noise of the mechanical accelerometer, the correlation method cannot be implemented for longer interrogation times. 
To verify
that the interferometer continues to operate properly, we analyze the probability distribution of the population
ratio $r$ over more than $200$ shots. 
Assuming that the phase shift of the atom accelerometer is uniformly scanned by the vibrations, the
probability density function of the population ratio is given by
\begin{multline}
	f_R(r)=
	\frac{1}{\pi}
	\int_0^\pi
	\frac{1}{\sigma_{\mathrm{B}}\sqrt{2\pi}} \\
	\exp\left(
	-\frac{(r-B-A\cos\theta)^2}{2\sigma_{\mathrm{B}}^2}
	\right)
	d\theta,
	\label{eq:PFD_interfero}
\end{multline}
where $A$ and $B$ are the amplitude and offset of the interferometer
signal, respectively, and $\sigma_{\mathrm{B}}$ is the standard
deviation of the offset Gaussian noise. Fig.\,\ref{fig:DD_atom_interferometry}(b) shows the probability
distribution of the population ratio,
for the longest interrogation time achieved on our experiment
$2T = 200\,\mathrm{ms}$ and for a detuning $\Delta=-1.21$\,GHz. 
The profile of the histogram is consistent with the expected distribution defined in Eq.\,\eqref{eq:PFD_interfero},  confirming that the atom
interferometer continues to operate properly even at long interrogation
time.

We characterize the performance of our ultracold atom accelerometer by estimating its
contrast $2A$ and offset noise $\sigma_{\mathrm{B}}$ using the Bayesian
method described in~\cite{pelluetAtomInterferometryEinstein2025}.
We then evaluate the single-shot acceleration sensitivity:
\begin{equation}
	\sigma_a
	=
	\frac{\sigma_{\mathrm{B}}}
	{2 A k_{\mathrm{eff}} T^2}.
	\label{eq:sensitivity_Bay}
\end{equation}
We benefit from the fast convergence of the Bayesian analysis to extract an 
acceleration sensitivity with only a small number of measurements.  
Consequently, the parameters $A$ and
$\sigma_{\mathrm{B}}$ are estimated for a sliding window of $30$ points, allowing to study the stability of the experiment over the
experimental runs. The acceleration
sensitivity is evaluated by the mean values of $A$ and
$\sigma_{\mathrm{B}}$ over the full data set using
Eq.\,\eqref{eq:sensitivity_Bay}. 
The uncertainties on $A$ and
$\sigma_{\mathrm{B}}$ are estimated from their standard deviation giving the uncertainty for the acceleration
sensitivity. 

\begin{figure}[!tb]
	\centering
	\includegraphics[width=\columnwidth]{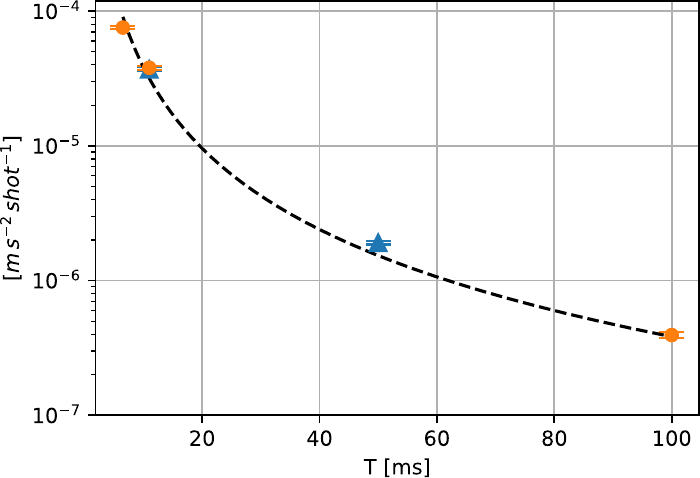}
	\caption{\textbf{Acceleration sensitivity as a function of the interrogation time.} The blue points correspond to spatial imaging detection, while the orange points correspond to spectroscopy detection. The error bars are the uncertainties calculated from the standard deviation of the experimental parameters $A$ and $\sigma_B$ during the full data set. The dashed line represents the expected scaling law of the sensitivity as $1/T^2$.}
	\label{fig:Sensitivity_DD}
\end{figure}

Fig.\,\ref{fig:Sensitivity_DD} shows the single-shot acceleration
sensitivity, defined in Eq.\,\eqref{eq:sensitivity_Bay}, as a function
of the interrogation time $T$ for both spatially resolved imaging
(blue) and spectroscopy detection (orange).  
Except for the case $2T=13\,\mathrm{ms}$, performed with a one-photon detuning $\Delta=-1.98\,\mathrm{GHz}$, the other measurements were performed with
$\Delta=-1.21\,\mathrm{GHz}$. Further details are provided in Appendix\,\ref{app:Detection and interferomter performances}.
The acceleration sensitivity follows the expected scaling law as $1/T^2$ over
the full range of interrogation times performed on our experiment, reaching a minimum
value of $(3.9 \pm 0.2)\times10^{-7}\,\mathrm{m}/\mathrm{s}^{2}$ per shot for $2T=200$\,ms. For this interrogation time,
the contrast $2A=(26\pm1)\,\%$ 
is decreased compared to the case with $2T=13\,\mathrm{ms}$ [Fig.\,\ref{fig:DD_atom_interferometry}(a)].
This additional contrast loss, discussed in Appendix~\ref{app:model:contr}, is not yet fully understood. However, it may originate from imperfections in the platform's parabolic motion, which induce unwanted Doppler-shift variations along its path.

Our ultracold atom accelerometer does not outperform our previous measurements with cold atoms~\cite{pelluetAtomInterferometryEinstein2025} at short
interrogation times, mainly because of the smaller atom number and consequently the detection noise. 
On the contrary, the ultracold atom interferometer achieves a better sensitivity at longer interrogation
times while increasing the interrogation time.
Finally, as expected, the accelerometer sensitivity is no longer limited by the residual
rotation rate of the platform, the main limitation being the maximum
interrogation time currently achievable in the EEB. 

\section{Impact of the Parasitic Transitions in double diffraction}
\label{sec:DDModel}

To explain the contrast loss of the atom interferometer due to the parasitic transitions in the double diffraction regime, we extend our ten-level numerical model
previously presented in~\cite{pelluetAtomInterferometryEinstein2025}. The main updates of the model are the
explicit calculation of the effective Rabi frequencies based on a realistic polarization, 
and the inclusion of parasitic Bragg transitions and spontaneous emission. 
A detailed description of the model used is reported in Appendix\,\ref{app:model}.

\begin{figure}[!tb]
	\centering
	\includegraphics[width=\columnwidth]
	{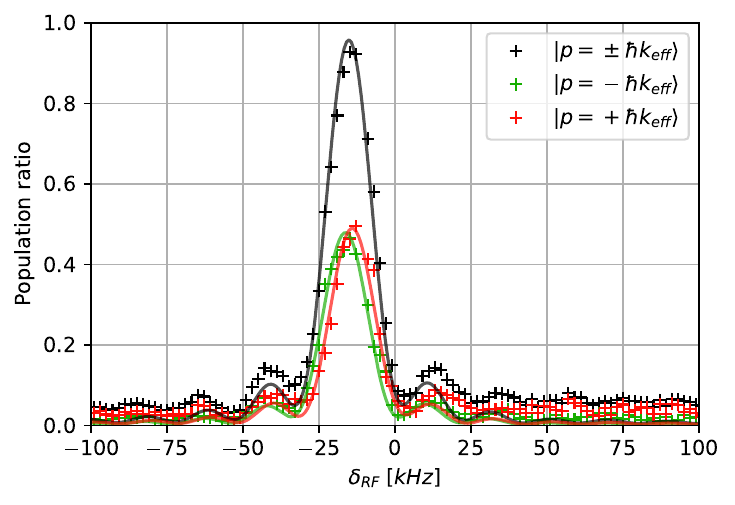}
	\caption{\textbf{Raman spectroscopy in the double diffraction regime:}
		Population ratio for the momentum states (black) as a function of the Raman detuning $\delta_{\mathrm{RF}}$, corresponding to the ratio of the atom number in $\ket{\mathbf{p}=\pm\hbar\mathbf{k}_{\mathrm{eff}}}$ and the total atom number.  The experimental data is acquired using the spatial fluorescence imaging. The population ratio in the individual momentum states $\ket{\mathbf{p}=+\hbar\mathbf{k}_{\mathrm{eff}}}$ and
		$\ket{\mathbf{p}=-\hbar\mathbf{k}_{\mathrm{eff}}}$ are plotted in red and green respectively.
The dots are experimental data while the solid lines
		represent the numerical simulations.}
	\label{fig:Resonance condition}
\end{figure}

Raman spectroscopy for a beamsplitter pulse of duration $\tau=52\,\mathrm{\mu s}$ and $\Delta=-1.98\,\mathrm{GHz}$ is shown in
Fig.\,\ref{fig:Resonance condition}. 
The transition probability is maximum for a Raman detuning
$\delta_{\mathrm{RF}}=\omega_1-\omega_2-\omega_{\mathrm{HF}}=-15\,\mathrm{kHz}$, corresponding to the two-photon recoil shift. The total
transfer efficiency reaches a maximum of approximately $93\,\%$. The experimental Raman spectroscopy matches our numerical
simulations. In particular, the small difference between the populations
transferred in the two opposite momentum states is consistent with
a residual Doppler shift of approximately $1\,\mathrm{kHz}$ (see Appendix\,\ref{app:EEB_instability}), and a polarization
of the Raman beam  
including an angular deviation from perfect orthogonality of $\theta'\approx3^\circ$
and an ellipticity angle $\varphi\approx2.5^\circ$ (see Appendix\,\ref{app:model:polar_rabi} for the definition of the polarization angles).

\begin{figure}[!tb]
	\centering
	\includegraphics[width=\columnwidth]{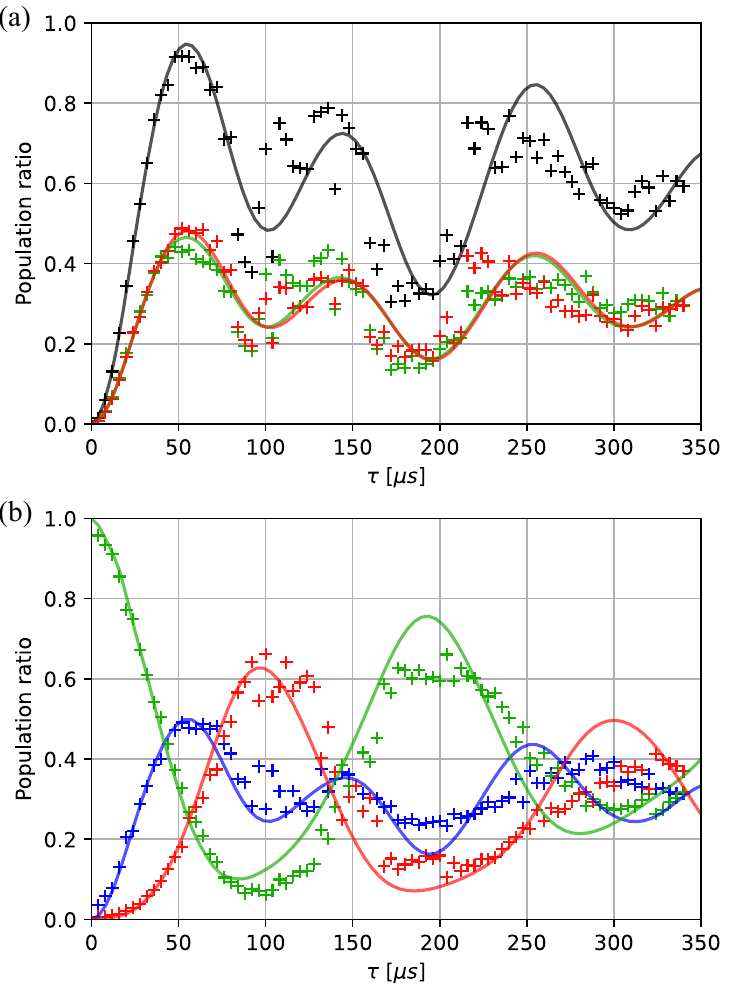}
	\caption{\textbf{Dynamics of the multilevel system in the double diffraction regime}
		Population ratio for the momentum states (black) as a function of the Raman detuning $\delta_{\mathrm{RF}}$, corresponding to the ratio of the atom number in $\ket{\mathbf{p}=\pm\hbar\mathbf{k}_{\mathrm{eff}}}$ and the total atom number.  The experimental data is acquired using the spatial fluorescence imaging. The population ratio in the individual momentum states $\ket{\mathbf{p}=+\hbar\mathbf{k}_{\mathrm{eff}}}$,
		$\ket{\mathbf{p}=-\hbar\mathbf{k}_{\mathrm{eff}}}$ and $\ket{\mathbf{p}=\pm\hbar\mathbf{k}_{\mathrm{eff}}}$ are plotted in red, green and black respectively, using the same color scheme as in Fig.\,\ref{fig:Resonance condition}; the population ratio in the $\ket{\mathbf{p}=0}$ are plotted in blue. The dots are experimental data while the solid lines represent the numerical simulations.		
		(a) The initial state is $\ket{\mathbf{p}=\mathbf{0}}$ corresponding to a beamsplitter pulse. 
		(b)  The initial state is $\ket{\mathbf{p}=-\hbar\mathbf{k}_{\mathrm{eff}}}$ corresponding to the mirror pulse for the lower arm of the interferometer.} 
	\label{fig:DD rabi}
\end{figure}

The dynamics of the Raman coupling are further characterized by
varying the pulse duration, revealing complex dynamics as expected
for a multilevel system~\cite{hePhaseShiftDoublediffraction2021}. 
The beamsplitter pulse, where atoms are all initially in $\ket{\textbf{p}=0}$ [Fig.\,\ref{fig:DD rabi}(a)], reaches a maximum
transfer efficiency of $\approx93\,\%$. For the mirror pulse, where atoms are initially in the $\ket{\textbf{p}=\pm\hbar k_{\mathrm{eff}}}$ [Fig.\,\ref{fig:DD rabi}(b)], the maximum efficiency
is $\approx65\,\%$.
Numerical simulations show that the transfer efficiency of the
mirror pulse is more strongly affected by the polarization imperfections.
Additionally, accounting for spontaneous
emission is required especially for long pulse duration, and is estimated to be at $\approx950$\,photons/s, which
is consistent with the Raman beam power and detuning (see Appendix\,\ref{app:model:spont_em}).

We calculate the expected contrast of the atom interferometer for an expansion energy corresponding to the thermal part $20$\,nK (see Appendix\,\ref{app:model:contr}) and get $45$\,\%,  
which is consistent with the experimental data shown $2A=46\,\%$ in Fig.\,\ref{fig:DD_atom_interferometry}(a).
In addition to the expansion energy, the contrast loss is also attributed to residual co-propagating, Bragg transitions due to non-ideal beam polarization, second-order transitions due to finite squared Raman pulses, velocity selection of the pulses, and spontaneous emission processes. A full model of the atom interferometer requires to include the interferences of the parasitic paths and is beyond the scope of this article.

\section{Conclusion}

In this work, we showed an ultracold atom accelerometer operating in the double diffraction
regime under microgravity conditions.
At short interrogation times, the output of the atom interferometer is correlated with a mechanical 
accelerometer to reconstruct the atomic fringes,
which demonstrated its sensitivity to acceleration with a scale factor multiplied by two compared to single diffraction, as expected in double diffraction. At longer interrogation times, we evaluate the performance using a Bayesian analysis of the distribution of the population ratio at the output of the atom interferometer and demonstrated an
acceleration sensitivity of $3.9 \pm 0.2\times10^{-7}~
\mathrm{m/s^{2}}$ per shot for 
$2T=200\,\mathrm{ms}$, representing an improvement by almost a factor 2 compared to our previous study using thermal atoms~\cite{pelluetAtomInterferometryEinstein2025}.
The performance of our device is currently limited by the available microgravity interrogation
time in our laboratory, which can be improved by extending the microgravity phase duration up to $500$\,ms, as well as by reducing the duration of the dipole trap decompression and the detection. 

Moreover we developed a numerical multilevel model to investigate the limitations of our experiment. The atom-light interaction in the double diffraction regime is not a pure effective three-level system and leads to  parasitic transitions. It includes high-order off-resonant diffraction processes as well as residual co-propagating and Bragg transitions due to polarization imperfections.
The effects of these processes are mitigated by the blast pulses but cannot be fully eliminated, as atoms undergoing parasitic transitions to $\ket{F=1}$ cannot be removed by the blast pulses.
The impact of these effects could be reduced with a better polarization
of the Raman beams, as well as pulse-shaping techniques~\cite{pfeifferDichroic2025}.

Finally, our instrument constitutes an experimental
testbed for the development of future space-based atom interferometers. More precisely, our ultracold atom interferometer in double diffraction reproduces the functioning of the space cold atom accelerometer developed for the CARIOQA pathfinder mission~\cite{levequeCARIOQADefinitionQuantum2023}.
For the next steps, our experiment will allow to investigate the long term stability and the systematic effects of these sensors. 
Therefore, our work paves the way towards a broad
range of space applications, from precision tests of fundamental physics to Earth observation, including 
tests of the Weak Equivalence Principle~\cite{Battelier2021}, as well as for
space-based geodesy~\cite{levequeGravityFieldMapping2021} or gravitation wave detection~\cite{el-neajAEDGEAtomicExperiment2020}.

\section*{Acknowledgments}

This work is supported by the French national space agency CNES (Centre National d’Etudes Spatiales), the European Space Agency (ESA), and co-funded by the European Union (CARIOQA-PMP and CARIOQA-PHB project) and PEPR (Programmes et Equipements Prioritaires de Recherche) France Relance 2030 QAFCA grant no.~ANR-22-PETQ-0005 QAFCA. For financial support, C. Metayer thanks CNES and ESA, I. Beitia Fernandez thanks CNES and M. Marchesini and R. Calviac thank CNRS. 


\appendix

\section{Preparation of the ultracold atom source}
\label{app:PrepSource}

\subsection{Production of a Bose-Einstein condensate in a dipole trap}
The preparation of the ultracold $^{87}$Rb atom  source starts
before the microgravity phase.
Atoms are loaded from a 2D-MOT into a three-dimensional magneto-optical
trap (3D-MOT) followed by a red detuned molasses, then transferred to a spatially modulated $1550$\,nm optical dipole trap
simultaneously with a gray-molasses cooling phase~\cite{Condon2019}.
The trap is subsequently compressed by increasing the laser power and evaporative cooling starts during the steady phase of the EEB platform
via two consecutive linear power ramps labeled ``Evap 1'' and ``Evap 2'' [Fig.\,\ref{fig:State_preparation}(a)]. 
Then, when the EEB platform starts to move, the dipole-trap power is
dynamically adjusted with four successive linear ramps to preserve optimal trapping conditions (``Evap 3''). In parallel, the different gravity phases of the EEB platform imply a relative misalignments of the laser beams which are compensated by acting on two piezo-actuated mirrors and two four-quadrants detectors detecting the nominal position of the dipole trap beams~\cite{LeMener2026}.

The Bose Einstein condensation (BEC) is reached at the beginning of the microgravity phase~\cite{Condon2019}. Then an additional $130\,\mathrm{ms}$ decompression ramp
brings the trap power to its minimum leading to the weakest trap frequency achievable in our experiment $\overline{\omega} = (\omega_x \omega_y \omega_z)^{1/3} = 14\,\mathrm{Hz}$. This full decrompression is done by minimizing the RF power on an acousto-optical modulator (AOM), leading to a laser power too weak to be calibrated accurately. Thus the trap frequency is actually determined by a measurement of the expansion of the BEC during time of flight which is modeled by a Castin-Dum scaling law \cite{Castin1996}.  Table~\ref{tab:DT_freq} shows the values of the laser power and the corresponding trap frequencies at each stage of the evaporation process.

Finally, the ultracold atom source contains $\sim 6 \times 10^{4}$ atoms with a condensed
fraction of $(45 \pm 10)\,\%$, varying across experimental realizations due to
residual acceleration fluctuations.
The temperature of the thermal component fluctuates from day to day between
$14$ and $30\,\mathrm{nK}$, whereas the condensate expansion energy varies between about $1$--$3\,\mathrm{nK}$.
We attribute these fluctuations to the residual misalignments of the laser beams not perfectly compensated by the action of the
piezo-actuators of the mirrors during the movement of the platform.

The preparation of the atomic cloud in $\left|F=2,m_F=0\right\rangle$ is done by spin distillation followed by a series of microwave pulses driving $\sigma_+$ and
$\pi$ polarized transitions during the evaporative cooling. This sequence is detailed below.

\begin{table}[b]
    \centering
    \caption{Laser power per laser beam of the dipole trap and mean geometric trap frequency obtained theoretically considering the geometry of our trap (more details in~\cite{LeMener2026}). For the last stage of the sequence, the laser power is too low to be calibrated accurately. Therefore, the trap frequency is provided by a Castin-Dum model. The numbers label the different stages of the sequence in red in Fig.\,\ref{fig:State_preparation}.}
    \renewcommand{\arraystretch}{1.2}
    \setlength{\tabcolsep}{3pt}

    \begin{tabular}{|l|c|c|}
		\hline
         & \textbf{Power (W)} & $\boldsymbol{\bar{\omega}}$ \textbf{(Hz)} \\
        \hline
        \textbf{Beginning of Compression (1)} & 12.5 & 1445 \\
        \textbf{Beginning of Evap 1 (2)} & 2.03 & 582 \\
        \textbf{Beginning of Evap 2 (3)} &$\sim 373 \times 10^{-3}$ & 250 \\
        \textbf{Beginning of Evap 3 (4)} & $\sim 124 \times 10^{-3}$ & 144 \\
        \textbf{Beginning of 2g (5)} & $\sim 148 \times 10^{-3}$ & 157 \\
        \textbf{End of 2g (6)} & $\sim 132 \times 10^{-3}$ & 148 \\
        \textbf{Beginning of decompression (7)} & $\sim 62 \times 10^{-3}$ & 102 \\
        \textbf{Before release (8)} & --- & 14 \\
		\hline
    \end{tabular}
    \label{tab:DT_freq}
\end{table}

\subsection{Spin distillation}

Spin distillation is the first step 
to prepare the atomic sample in the desired spin state [Fig.\,\ref{fig:State_preparation}(b)]. During the evaporative cooling in standard gravity ($1g$), a magnetic-field gradient of $14\,\mathrm{G/cm}$ is applied using the quadrupole field generated by the 3D-MOT coils.

At the end of the spin distillation process, the atoms are in the state $\left|F=1,m_F=-1\right\rangle$ state, which is significantly easier to prepare than the other Zeeman states. 
As a low-field-seeking state, it is naturally favored by the geometry of our apparatus. 
In particular, the dipole trap is located below the center of the quadrupole field; a configuration optimized for loading atoms from a falling optical molasses in standard gravity. 
The resulting magnetic field gradient potential for the atoms in $\ket{F=1,m_F=-1}$ atoms compensates the potential gradient due to gravity, whereas the atoms in $\ket{F=1,m_F=+1}$ atoms experience an additional downward force. 
Consequently, the effective potential gradient is stronger for  $\ket{F=1,m_F=+1}$ than for $\ket{F=1,m_F=-1}$, favoring the evaporation of the atoms in  $\ket{F=1,m_F=+1}$. 
The atoms in the magnetically insensitive state $\ket{F=1,m_F=0}$ do not benefit from the magnetic compensation against gravity and also escape preferentially from the trap during evaporation.

\subsection{Microwave sequence: preparation of the atoms in $\ket{F=2,m_F=0}$ }

\begin{figure}
  \centering
  \includegraphics[width=\columnwidth]{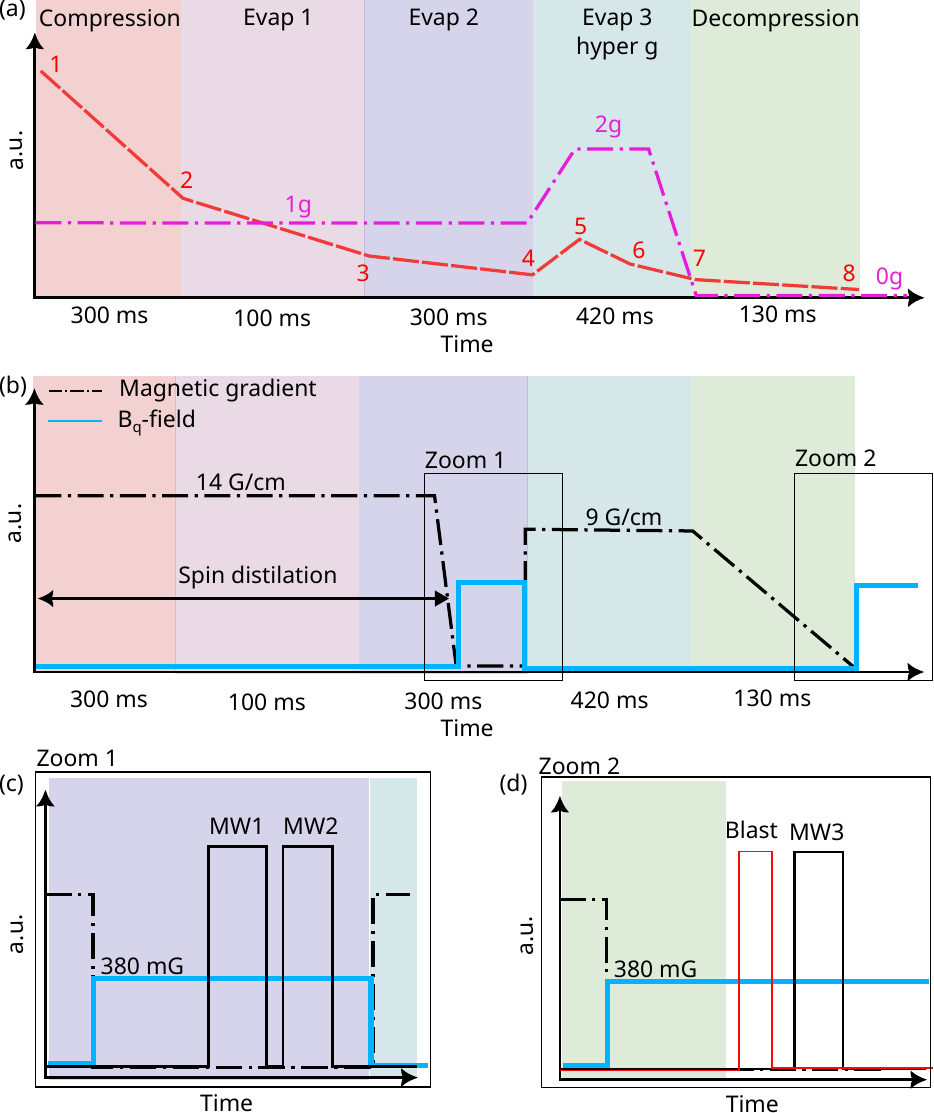}
  \caption{\textbf{Preparation of the ultracold atom source.} (a) Schematic view of the dipole trap laser power ramps (red dashed line) and the different acceleration phases (purple dash-dotted line). The evolution of the laser power is not at scale for clarity of the figure. The red numbers label the different phases which are also referenced in Table~\ref{tab:DT_freq} and correspond to the exact time for which the trap frequencies are calculated. (b) Temporal sequence of the state preparation showing the control of the magnetic-field gradient (black dash-dotted line) and the activation of the magnetic field to define the quantization axis (cyan line).
(c) Zoom-in on the temporal sequence immediately before the start of the experimental parabola. The first microwave pulse MW1 is a $\sigma_+$ transition that transfers the atoms from $\ket{F=1,m_F=-1}$ to $\ket{F=2,m_F=0}$. Then a second microwave $\pi$ pulse polarized MW2 transfers the
atoms to $\ket{F=1,m_F=0}$. (d) Zoom-in on the temporal sequence at the end of the decompression ramp. After the atoms are released from the trap, a non-retroreflected laser pulse removes the remaining atoms in the $\ket{F=2}$ hyperfine state. Finally a third microwave pulse MW3 transfers the atoms from $\ket{F=1,m_F=0}$ to $\ket{F=2,m_F=0}$, preparing the sample for the atom interferometer.}
  \label{fig:State_preparation}
\end{figure}

At the end of the spin distillation process, the atoms are predominantly in the
$\left|F=1,m_F=-1\right\rangle$ state. A
$\sigma_+$-polarized microwave pulse (MW1) is then applied to transfer
the atoms into the magnetically insensitive state
$\left|F=2,m_F=0\right\rangle$ [Fig.\,\ref{fig:State_preparation}(c)].
To lift the degeneracy between the Zeeman sublevels, a homogeneous
magnetic field $B_q=380\,\mathrm{mG}$ is applied.
The $245~\mu\mathrm{s}$-long microwave pulse achieves a transfer
efficiency of $91\,\%$, limited by the magnetic-field instability.

Since the MW1 transition is sensitive to magnetic field fluctuations,
the pulse is applied during the $1g$ phase, when the EEB actuators
are inactive and magnetic perturbations are minimized.
During this phase, the atoms remain confined in the dipole trap.
However, the collisional properties of the $\ket{F=2}$ manifold
are unfavorable, so the atoms are immediately transferred to
$\left|F=1,m_F=0\right\rangle$ using a $\pi$-polarized microwave
pulse (MW2) with a duration of $106~\mu\mathrm{s}$.

During the hypergravity phase, the quadrupole field of the 3D-MOT coils is switched
back on to maintain a nonzero magnetic field  and prevent unwanted spin flips.
During the trap decompression in microgravity, this quadrupole field
is ramped down linearly while a quantizing magnetic field oriented along the Raman beams is switched on.

At the end of the decompression ramp, a blast pulse is applied to remove residual atoms in the $\ket{F=2}$ manifold
[Fig.\,\ref{fig:State_preparation}(d)].
Finally, a $\pi$-polarized microwave pulse (MW3) transfers the
atoms from $\left|F=1,m_F=0\right\rangle$ to
$\left|F=2,m_F=0\right\rangle$ with an efficiency of $98\,\%$,
thereby preparing the atomic sample for the atom interferometer.

\section{Impact of the detection and the one-photon detuning on the performances of the atom interferometer}
\label{app:Detection and interferomter performances}

\begin{figure}
	\centering
	\includegraphics[width=\columnwidth]{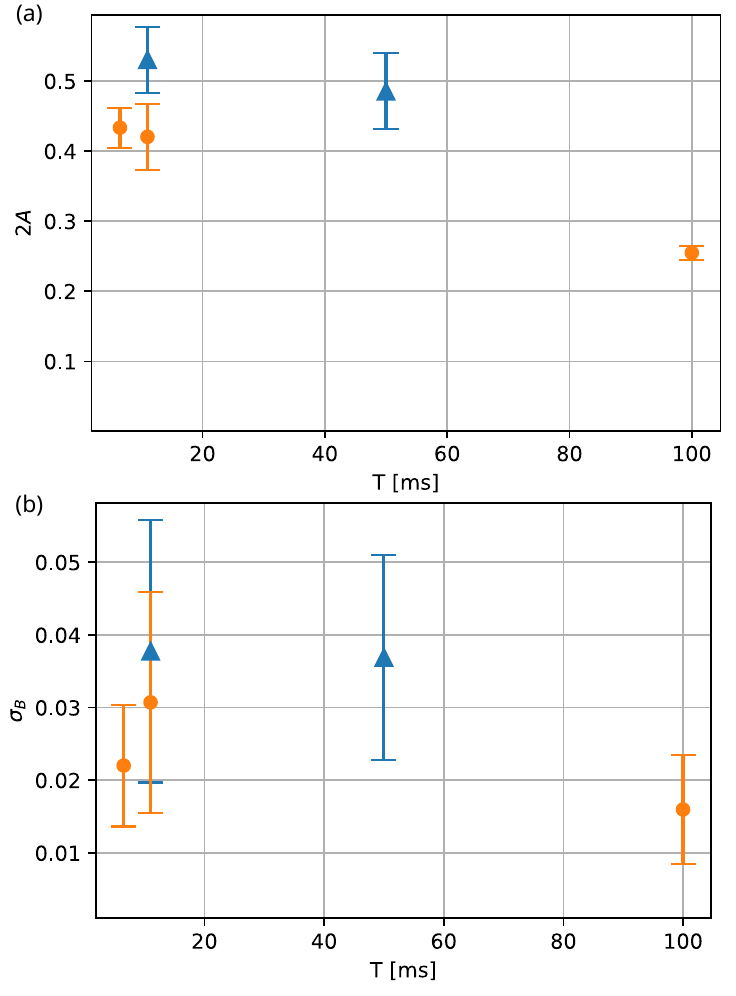}
	\caption{\textbf{Comparison of spatial imaging and spectroscopy detection performances.}
		(a) Interferometer contrast $2A$ as a function of interrogation time $T$.
		(b) Offset noise $\sigma_B$ as a function of interrogation time $T$.
		Blue triangles correspond to spatial imaging detection, while orange squares correspond to spectroscopy detection.
		Error bars represent the fluctuations of the estimated parameters over the full data set of 300 points.}
	\label{fig:2A_sigma_B}
\end{figure}

\subsection{Impact of the detection on the contrast and the offset noise}
The population ratio at the output of the atom interferometer is estimated using either a spectroscopy detection system or a spatially resolved imaging system. Spectroscopy detection relies on two sequential resonant light pulses, of duration $80~\mu\mathrm{s}$ each, which address selectively the $\ket{F=2}$ state and both the $\ket{F=1}$ and $\ket{F=2}$ states, respectively. The temporal fluorescence signal is collected by a photomultipler tube detector (PMT).
In contrast, spatial imaging using an EMCCD camera allows us to detect the momentum states $\ket{\mathbf{p}=0}$ and $\ket{\mathbf{p}=\pm\hbar\mathbf{k}_{\mathrm{eff}}}$. It relies on a single $80~\mu\mathrm{s}$ fluorescence pulse including repumping light to image both internal states simultaneously. 

Fig.\,\ref{fig:2A_sigma_B} shows the contrast $2A$ and offset noise $\sigma_B$ estimated from the Bayesian analysis for different interrogation times. 
The contrast $2A$ seems systemically higher for spatial imaging, 
compared to spectroscopy detection. 
A first effect can be attributed to the ability of the imaging detection to spatially selecting the desired diffraction orders while rejecting the parasitic ones, thereby reducing the contribution of unwanted momentum states in the measurement of the population ratio. 

Furthermore, another effect is related to the partial condensation of the atomic source. Indeed the analysis of the spatial imaging is performed within a square region of interest (ROI) whose dimensions are set to the $e^{-2}$ radius $\sigma$ of the atomic cloud. 
This ROI preferentially selects the central region of the cloud, ``filtering'' the atoms with the lowest expansion energies,  
 for which the double diffraction Raman transitions are expected to be more efficient. 

The offset noise seems slightly higher for spatial imaging than for spectroscopy detection [Fig.\,\ref{fig:2A_sigma_B}(b)] but both measurements are consistent regarding the uncertainties. No clear discrepancy between the two detection methods can be identified and the slight difference in the contrast is not significant enough to impact  strongly the final acceleration sensitivity. 

\subsection{Optimization of the one-photon detuning}
At constant Raman laser power,
increasing the one-photon detuning has the advantage to mitigate the spontaneous emission while limiting the ``energy bandwidth'' of the diffraction process and thus reducing the off-resonant transitions, such as
second-order Raman and residual Bragg transitions, the latter being due to imperfect polarization.
By increasing the detuning and thus the pulse duration from
$\Delta=-1.21\,\mathrm{GHz}$ with $\tau=24$\,µs to
$\Delta=-1.98\,\mathrm{GHz}$ with $\tau=52$\,µs, the efficiency
of the beamsplitter pulse increases from $85\,\%$ to $92\,\%$, while the
population in the higher momentum states
$\ket{\mathbf{p}=\pm2\hbar \mathbf{k}_{\mathrm{eff}}}$ decreases
from $2\,\%$ to $0.5\,\%$. The larger detuning also reduces spontaneous
emission from $\approx2600$ to $\approx950\,\mathrm{photons/s}$.
However, the efficiency of the mirror pulse is higher at the smaller
detuning, reaching $75\,\%$ compared to $65\,\%$ at the larger detuning.
This reduction in efficiency is attributed to the velocity selection induced by the longer pulse duration. These competing effects
therefore tend to compensate for each other, resulting in similar
interferometer contrasts for both detunings [see Fig.\,\ref{fig:2A_sigma_B} (a)].


\section{Limitation of the Raman pulse efficiency on the EEB moving platform}
\label{app:EEB_instability}
\begin{figure}[!tb]
  \centering
  \includegraphics[width=\columnwidth]{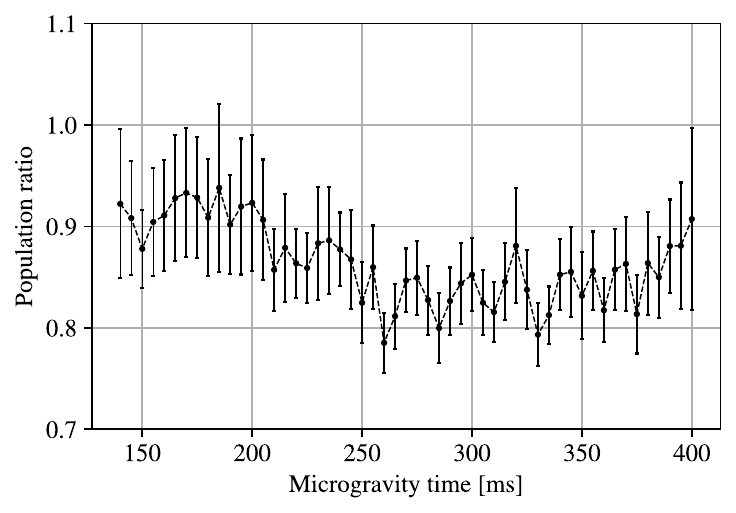}
  \caption{\textbf{Efficiency of the double diffraction Raman pulse on the EEB platform.}  (a) Efficiency of the Raman pulse beamsplitter at different times during the parabolic trajectory ($0g$ phase). The population ratio is evaluated using spectroscopy detection.}
  \label{fig:Stability EEB}
\end{figure}

The Einstein Elevator in Bordeaux (EEB) enables highly repeatable and reproducible parabolic trajectories thus allowing large statistical studies~\cite{pelluetAtomInterferometryEinstein2025}.
Every 20~s, our facility allows to perform atom interferometry in microgravity ($0g$) during 400~ms.  
During this phase, the residual peak-to-peak acceleration is approximately $\pm 20\,\mathrm{mg}$ in the vertical direction with a shot to shot reproducibility below 2~mg ($1\,\mathrm{mg}\simeq9.81\,\mathrm{mm/s^2}$). To assess the impact of this residual acceleration on our results, we measure the transfer efficiency of a Raman beamsplitter pulse at different times during the parabolic trajectory. 
As shown in Fig.\,\ref{fig:Stability EEB}, the efficiency decreases from 92\,\% to 80\,\%. 
This variation could be attributed to Doppler shifts arising from the relative velocity between the atomic cloud and the reference mirror attached to the EEB platform, leading to a residual Raman detuning.

Based on our model described in Appendix\,\ref{app:model}, we estimate that this efficiency loss of the Raman transition is compatible with residual velocities of up
to $\approx 5\,\mathrm{mm/s}$, corresponding to a mean Doppler shift
of $\approx 6\,\mathrm{kHz}$ experienced by the atoms. In addition,
the motion of the platform during parabolic flight bends the Raman
fibre, which may induce variations in the polarization of the Raman
beams. These polarization fluctuations could also contribute to the
observed fluctuations in the beamsplitter pulse efficiency.

\section{Numerical model of the atom interferometer in double diffraction}
\label{app:model}
\begin{figure}[!tb]
	\centering
	\includegraphics[width=\columnwidth]{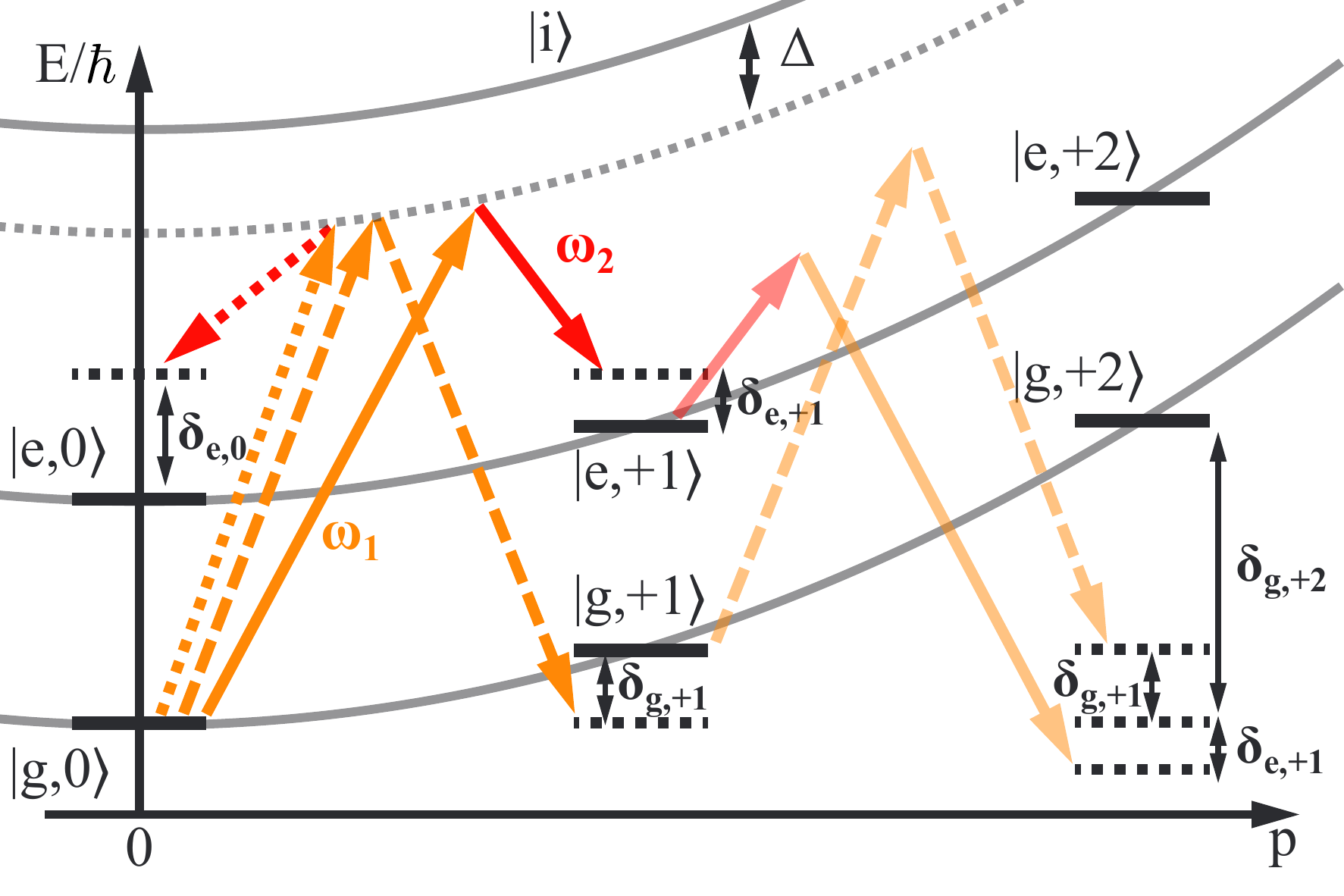}
	\caption{\textbf{10-level system and multi-two-photon transitions considered in the model.}
	In microgravity the initial momentum of the ultracold atom source is $\mathbf{p}_0=0$. The full system is symmetric, and only the positive momentum states are drawn for clarity of the figure. 
	Solid lines represent the desired counter-propagating transitions, contributing to the double-diffraction interferometer; dashed lines are for Bragg transitions; dotted lines are for co-propagating ones. Second order counter-propagating and Bragg transitions are shown in faint colours. The gray line labeled $\ket{i}$ indicates the manifold of hyperfine levels. The image is not to scale.}
	\label{fig: Annex E 10 level system}
\end{figure}
We extend the model described in Pelluet et al.~\cite{pelluetAtomInterferometryEinstein2025} to study the atom interferometer in the double diffraction regime, by including parasitic Bragg transitions and atom loss due to spontaneous emission. For clarity of Fig.\,\ref{fig: Annex E 10 level system} and the Hamiltonian of Eq.\,\eqref{eq:H}, we simplify the notations used in the core of the text.
We label the two long-lived electronic ground states of Rubidium $\ket{g}=\ket{F=1,m_F=0}$ and $\ket{e}=\ket{F=2,m_F=0}$ separated in frequency by $\omega_{\mathrm{HF}}$. Each atom can be excited by integer multiples of the photon momentum $\hbar \mathbf{k_{\rm eff}}$. We constraint the Hilbert space to the momentum states $\{0,\pm \hbar \mathbf{k_{\rm eff}},\pm 2 \hbar \mathbf{k_{\rm eff}}\}$, resulting in a 10-level model of the atom. This assumption is justified because the Raman pulses have a Fourier width similar to $\omega_{\rm R}$. As a result, higher order momentum states ($\pm N \hbar \mathbf{k_{\rm eff}}$ with $N > 2$) are not significantly populated due to their larger detunings. We label these bare states by $\ket{g,j}$ and $\ket{e,j}$, where $j = 0, \pm 1, \pm 2$ is an integer representing the momentum state $+ j \hbar \mathbf{k_{\rm eff}}$. The full atom-light system is represented by a energy-momentum diagram shown in Fig.\,\ref{fig: Annex E 10 level system}.

In this work, we focus on the efficiency of the atomic beamsplitter and mirror pulses to evaluate the impact of the parasitic transitions. The theoretical description of the full interferometer is beyond the scope of this article

\subsection{Beams Polarization and Rabi Frequencies}
\label{app:model:polar_rabi}
To be able to compare our simulations with the experimental data, we calculate the Rabi frequencies from the Raman beam polarization and intensity.
We define the ellipticity of polarization with the angle $\varphi$, and the angle between the $x$-axis and the ellipse major axis as $\theta$. We then consider the incoming beam as a reference for the polarization frame ($\theta_i=0$), and we define the reflected beam having $\theta_r=\pi/2+\theta'$ where $\theta'$ is the deviation from orthogonality. The electric  field component of the Raman beams in the $(\hat x,\hat y,\hat z)$ quantization frame, with $\hat z\parallel\textbf{k}_\mathrm{eff}$, are thus defined as
\begin{equation}
	\resizebox{\columnwidth}{!}{$
	\begin{cases}
	\textbf{E}_i = E_0 e^{i\phi_i}
	\begin{pmatrix}
		\cos(\varphi) \\
		i\sin(\varphi) \\
		0
	\end{pmatrix} \\
	\textbf{E}_r = E_0 e^{i\phi_r}
	\begin{pmatrix}
		\cos(\frac{\pi}{2}+ \theta')\cos(\varphi) -i\sin(\frac{\pi}{2}+\theta')\sin(\varphi) \\
		\sin(\frac{\pi}{2}+\theta')\cos(\varphi) +i\cos(\frac{\pi}{2}+\theta')\sin(\varphi) \\
		0
	\end{pmatrix}
	\end{cases}
	$}
\end{equation}
where $E_0$ is the field amplitude, $i$ ($r$) labels the incoming (reflected) beam, and $\phi_{i(r)}=\textbf{k}_{i(r)}\cdot\textbf{r}-i\omega_{i(r)} t$ are the phase of the corresponding beam. Here $\omega_{i(r)}$ can be either $\omega_1$ or $\omega_2$, depending on which frequency we are considering for the given transition, $\textbf{k}_{i(r)}$ is the corresponding single-photon wavevector, and $\textbf{r}$ is the position of the atom.
The electric field can be then decomposed on the following spherical basis:
\begin{equation}
	\begin{cases}
		\hat{\varepsilon}_+ &= - \dfrac{\hat{x} + i \hat{y}}{\sqrt{2}}\\
		\hat{\varepsilon}_0 &=   \hat{z}\\
		\hat{\varepsilon}_- &= + \dfrac{ \hat{x} - i \hat{y}}{\sqrt{2}}
	\end{cases}~.
\end{equation}
We finally project the field onto it: $\bm{\mathcal{E}}= \textbf{E} \cdot \left( \hat{\varepsilon}_+^*,~\hat{\varepsilon}_0^*,~\hat{\varepsilon}_-^* \right)$.

Considering the laser intensity to be spatially homogeneous, we can calculate the two-photon Rabi frequency of the two-photon Raman transition:
\begin{equation}
	\Omega_{\alpha\rightarrow\beta} =
		\frac{1}{\hbar^2} \sum_{i,q} \frac{ \bra{\beta}{\bm{\mathcal{E}}^{\downarrow}_q}^*\cdot\textbf{d}\ket{i} \cdot {\bra{i}\bm{\mathcal{E}}^{\uparrow}_q}\cdot\textbf{d}\ket{\alpha} }{2\Delta_i}
	\label{eq:Omega_eff}
\end{equation}
 where $\alpha$ and $\beta$ refer to the initial and final state of the transition respectively, $i$ stands for all the possible intermediate states (corresponding to the hyperfine structure $\ket{F'}$ of the $\mathrm{D}_2$ transition for \textsuperscript{87}Rb) of the two-photon transition, $\Delta_i$ are the one-photon detunings; $\mathcal{E}_q^{\uparrow (\downarrow)}$ is the amplitude of the electric field projected on the polarization $\hat{\varepsilon}_q$ for the absorbed photon   (respectively stimulated emitted) in the two-photon process, and $\textbf{d}$ is the atomic dipole operator.

\subsection{Hamiltonian of our 10-level system}
\label{app:model:H}
To simulate the time evolution of the 10 states considered during each Raman pulse of the interferometer, we first use Eq.\,\eqref{eq:Omega_eff} to define the coupling terms of the various transitions. For the counter-propagating Raman transition ($R$) we have $\alpha\neq\beta$ with two contiguous momentum states whereas the co-propagating transitions ($co$) couple two states with the same momentum; the Bragg ($B$) transitions couple the same internal state $\alpha=\beta$ and two contiguous momentum states. The coupling terms are thus:
\begin{equation}
	\label{eq:Rabi_freqs}
	\begin{cases}
		\vspace*{3pt}
		\chi_R&= \dfrac{\Omega_R}{2} \\\vspace*{3pt}
		\chi_B&= \dfrac{\Omega_B}{2} \\
		\chi_{co}&= \dfrac{\Omega_{co}}{2}
	\end{cases}~.
\end{equation}
The full Hamiltonian then includes the different coupling terms
\begin{equation}
	\resizebox{\columnwidth}{!}{$
	\mathbb{H} = \hbar~
	\begin{blockarray}{cccccccccc@{\hspace{6pt}}r}
		\scriptstyle{\ket{g,-2}} & \scriptstyle{\ket{g,-1}} & \scriptstyle{\ket{g,0}} & \scriptstyle{\ket{g,+1}} & \scriptstyle{\ket{g,+2}} & \scriptstyle{\ket{e,-2}} & \scriptstyle{\ket{e,-1}} & \scriptstyle{\ket{e,0}} & \scriptstyle{\ket{e,+1}} & \scriptstyle{\ket{e,+2}} & \\
		\begin{block}{[cccccccccc]l}
			\rule{0pt}{12pt}\delta_{g,-2} & \chi_{B}^* & 0 & 0 & 0 & \chi_{co}^* & \chi_{R}^* & 0 & 0 & 0 & \scriptstyle{\ket{g,-2}}\\
			\chi_{B} & \delta_{g,-1} & \chi_{B}^* & 0 & 0 & \chi_{R}^* & \chi_{co}^* & \chi_{R}^* & 0 & 0 & \scriptstyle{\ket{g,-1}}\\
			0 & \chi_{B} & 0 & \chi_{B}^* & 0 & 0 & \chi_{R}^* & \chi_{co}^* & \chi_{R}^* & 0 & \scriptstyle{\ket{g,0}}\\
			0 & 0 & \chi_{B} & \delta_{g,+1} & \chi_{B}^* & 0 & 0 & \chi_{R}^* & \chi_{co}^* & \chi_{R}^* & \scriptstyle{\ket{g,+1}}\\
			0 & 0 & 0 & \chi_{B} & \delta_{g,+2} & 0 & 0 & 0 & \chi_{R}^* & \chi_{co}^* & \scriptstyle{\ket{g,+2}}\\
			\chi_{co} & \chi_{R} & 0 & 0 & 0 & \delta_{e,-2} & \chi_{B}^* & 0 & 0 & 0 & \scriptstyle{\ket{e,-2}}\\
			\chi_{R} & \chi_{co} & \chi_{R} & 0 & 0 & \chi_{B} & \delta_{e,-1} & \chi_{B}^* & 0 & 0 & \scriptstyle{\ket{e,-1}}\\
			0 & \chi_{R} & \chi_{co} & \chi_{R} & 0 & 0 & \chi_{B} & \delta_{e,0} & \chi_{B}^* & 0 & \scriptstyle{\ket{e,0}}\\
			0 & 0 & \chi_{R} & \chi_{co} & \chi_{R} & 0 & 0 & \chi_{B} & \delta_{e,+1} & \chi_{B}^* & \scriptstyle{\ket{e,+1}}\\
			\rule[-6pt]{0pt}{12pt} 0 & 0 & 0 & \chi_{R} & \chi_{co} & 0 & 0 & 0 & \chi_{B} & \delta_{e,+2} & \scriptstyle{\ket{e,+2}} \\
			\end{block}
		\end{blockarray}
		$}
	\label{eq:H}
\end{equation}
where the diagonal terms correspond to the relative energy splittings of the 10 states (cfr Fig.\,\ref{fig: Annex E 10 level system}):
\begin{equation}
	\begin{cases}
		\delta_{g,-2}&= -(4\omega_{\mathrm{R}}-2\omega_D)        \\
		\delta_{g,-1} &= -(\omega_{\mathrm{R}}-\omega_D)         \\
		\delta_{g,+1} &= -(\omega_{\mathrm{R}}+\omega_D)         \\
		\delta_{g,+2}&= -(4\omega_{\mathrm{R}}+2\omega_D)        \\
		\delta_{e,-2}&= \delta_{g-2} +   \delta_{\mathrm{RF}}\\
		\delta_{e,-1} &= \delta_{g-1} +    \delta_{\mathrm{RF}}\\
		\delta_{e,0} &=                  \delta_{\mathrm{RF}}\\
		\delta_{e,+1} &= \delta_{g+1} +    \delta_{\mathrm{RF}}\\
		\delta_{e,+2}&= \delta_{g+2} +   \delta_{\mathrm{RF}}\\
	\end{cases}
	\label{eq:10x10detunings}
\end{equation}
with $\omega_{\mathrm{R}}=\hbar |\mathbf{k}_{\rm eff}|^2 / 2m$ the two-photon recoil frequency, $\delta_{\mathrm{RF}}=(\omega_1-\omega_2)-\omega_{\mathrm{HF}}$, and $\omega_D=\omega_{D}^v+\omega_{D}^0$ the Doppler shift. For clarity we separate the term corresponding to the velocity distribution of the atomic source  $\omega_D^v = \mathbf{k}_{\rm eff}\cdot\mathbf{v}$, and  $\omega_D^0=\mathbf{k}_{\rm eff}\cdot\mathbf{v}_0$ being the contribution due to a residual velocity of the center of mass, compared to the reference mirror.

We define the normalized state vector $\bm{\Pi}$ corresponding to the states amplitudes: $|\bm{\Pi}|=1$. Its evolution during a Raman pulse of duration $\tau$ is computed using the evolution operator of the Hamiltonian in Eq.\,\eqref{eq:H}:
\begin{equation}
	\bm{\Pi}(\omega_D,\tau) = \exp\left(-i \mathbb{H} \tau / \hbar \right) \cdot \bm{\Pi}_0~.
	\label{eq:P_tau}
\end{equation}


We model the expansion energy, expressed in equivalent temperature $\mathcal{T}$, with a Gaussian probability distribution of the Doppler shift $\omega_D$:
\begin{equation}
	\begin{cases}
		\rho_D\left(\omega_D\right) = \dfrac{1}{\sqrt{\pi\sigma_D^2}} \exp\left[- \dfrac{\left(\omega_D^v\right)^2}{\sigma_D^2} \right] \\
		\sigma_D = \sqrt{\dfrac{2k_B\mathcal{T}}{m}}  \left| \textbf{k}_{\rm eff} \right|
	\end{cases}~.
\end{equation}
In our simulation, $\rho_D$ is decomposed in $250$ discrete elements of width $d_\omega=\sigma_D/250$, in the range $\omega_D^v\in\left[ -3\sigma_D, +3\sigma_D \right]$, including $\approx99.99\,\%$ of the atoms in the velocity distribution. We then evaluate the Raman interactions for each slice, weighting the final population with the distribution $\rho_D$ distribution and them summing them, which yields the population vector
\begin{equation}
	\mathbf{P}(\tau) = \sum_{\omega_D} d_\omega~\rho(\omega_D) ~ \textbf{P}_{\bm{\Pi}}(\omega_D,\tau)
	\label{eq:P_vect}
\end{equation}
where $\textbf{P}_{\bm{\Pi}}=\left( \Pi_1^2, \Pi_2^2, \dots, \Pi_{10}^2 \right)$ corresponds to the states populations for a given velocity class, and the components of $\textbf{P}$ correspond to the states populations of the whole atomic cloud.

\subsection{Spontaneous Emission during a Raman pulse}
\label{app:model:spont_em}
The probability to lose atoms by spontaneous emission is not negligeable, especially when we model the dynamics while increasing the pulse duration $\tau>50~\mu$s. Atoms undergoing incoherent scattering are still detected and this effect effectively damp the dynamics of the multi-level system during a Raman pulse. We included this effect in our simulation with a simplified model. 

The incoherent scattering rate is related to the optical parameters~\cite{footAtomicPhysics2004}
\begin{equation}
	\Gamma'= \frac{\Gamma}{2} \frac{s_0}{1+ s_0 + 4\left( \frac{\Delta}{\Gamma} \right)^2}
	\label{eq:Gamma_incoh-weighted}
\end{equation}
where $\Gamma/2\pi\simeq6.067$\,MHz is the natural linewidth of the transition, $\Delta$ is the one-photon detuning, and $s_0$ is the saturation parameter~\cite{dalibardLaserCoolingAtomic2015}:
\begin{equation}
	s_0=\frac{I}{I_{\rm sat}(\hat{\varepsilon})} = 2 \frac{\left|\tilde{\Omega}(\hat{\varepsilon})\right|^2}{\Gamma^2} 
	\label{eq:Isat-incoh}
\end{equation}

where the dependence on the polarization $\hat{\varepsilon}$ is made explicit, and $\tilde{\Omega}(\hat{\varepsilon})$ is the total effective Rabi frequency for a one-photon transition. Assuming that all atoms are in a $m_F=0$ state during their coherent evolution (see the description of the state preparation in Appendix\,\ref{app:PrepSource}), we take into account all possible couplings between all hyperfine states
\begin{equation}
	\tilde{\Omega}(\hat{\varepsilon}) = \frac{1}{\hbar} \sum_{j=1}^{2}\sum_{i=0}^{3} \braket{F'=i|\bm{\mathcal{E}}(\hat{\varepsilon})\cdot\textbf{d}|F=j}
	\label{eq:RabiFreq-incoherent}
\end{equation}
where $\bm{\mathcal{E}}(\hat{\varepsilon})$ is the electric field of one of the Raman frequency, and $\braket{F'=i|\bm{\mathcal{E}}(\hat{\varepsilon})\cdot\textbf{d}|F=j}$ is the dipole interaction term~\cite{steckRubidium87Line2001}. Considering the laser specifications of our experiment, we estimate $\Gamma'\approx 950\,\mathrm{photons/s}$, which is consistent with the curves in Fig.\ref{fig:DD rabi}, obtained with a detuning $\Delta=-1.98$\,GHz.

From the state vector $\mathbf{P}(\tau)$ calculated after a Raman pulse of duration $\tau$ in Eq.\eqref{eq:P_vect}, we can now include the spontaneous emission taking into account the atom loss in each state $\mathbf{P}_{\rm coh}(\tau)$ and a total offset population $P_{\rm inc} (\tau)$ corresponding to a hypothesis of equal redistribution of a small amount of the atoms between the $\ket{F=1}$ manifold and the $\ket{F=2}$ manifold due to the spontaneous emission process:
\begin{equation}
	\begin{cases}
		\mathbf{P}_{\rm coh} (\tau) = \mathbf{P}(\tau) ~ e^{-\Gamma'\tau  }    \\
		P_{\rm inc} (\tau) =  1 - e^{ -  \Gamma'\tau} 
	\end{cases}
	~.
	\label{eq:P_incoh-general}
\end{equation}

The effective state population vector is finally $\mathbf{\tilde P}(\tau)=\mathbf{P}_{\rm coh} (\tau)+P_{\rm inc}(\tau)$ which contains the information to evaluate the population ratio $r$ either on the external or the internal states. 

\subsection{Contrast of the atom interferometer}
\label{app:model:contr}
We now evaluate the impact of the reduced efficiency of the Raman transitions on the contrast of the atom interferometer. Here, for simplicity, we neglect the impact of the parasitic states which are blasted away during the interferometer sequence, as well as the wavepackets which do not recombine spatially at the second beamsplitter. This leads to an interference between two waves of amplitude $A_1$ and $A_2$, and the interferometer has a contrast $2A=4A_1 A_2$. By adapting the work of Stoner et al.~\cite{stoner_analytical_2011}, we obtain the relation between the contrast and the efficiency of each Raman pulse:
\begin{equation}
	2A \approx 4 ~ \sqrt{P_{BS1}^+ P_{BS1}^-}~\sqrt{P_{M}^+ P_{M}^-}~\sqrt{P_{BS2}^+ P_{BS2}^-}~.
	\label{eq:contrast}
\end{equation}
where $P_{BS1}^\pm$ are the maximum population transfer of the first beamsplitter pulse for the two external state $\pm \hbar \mathbf{k}_{\rm eff}$ respectively, while $P_{M}^+$ ($P_{M}^-$) is the transition probability from $+\hbar \mathbf{k}_{\rm eff}$ to $-\hbar \mathbf{k}_{\rm eff}$ (respectively from $-\hbar \mathbf{k}_{\rm eff}$ to $+\hbar \mathbf{k}_{\rm eff}$). Likewise, $P_{BS2}^\pm$ are the maximum population transfer of the second beamsplitter from $\pm\hbar \mathbf{k}_{\rm eff}$ respectively to $\mathbf{p}=0$.

Our model allows us to numerically evaluate all the transition probabilities in Eq.~\eqref{eq:contrast}. For an expansion energy of \(k_B\times 20\,\mathrm{nK}\), it predicts a contrast of \(45\,\%\) for \(\Delta=-1.98\,\mathrm{GHz}\) and \(53\,\%\) for \(\Delta=-1.21\,\mathrm{GHz}\). These results are in good agreement with the experimental values obtained for interrogation times ranging from \(T=6.5\) to \(50\,\mathrm{ms}\), as shown in Fig.~\ref{fig:2A_sigma_B}(a). However, the simulations does not reproduce the additional contrast loss observed at \(T=100\,\mathrm{ms}\).
This discrepancy is not due to temperature effects alone: under analogous experimental conditions, the expected contrast remains \(51\,\%\) even in the worst-case temperature scenario of \(30\,\mathrm{nK}\).

As discussed in Appendix~\ref{app:EEB_instability}, the Raman pulse efficiency degrades throughout the migrogravity time, leading to an additional contrast loss as the interrogation time increases.

\bibliographystyle{apsrev4-2}
\bibliography{biblio}

\end{document}